\documentclass[sigconf]{acmart}

\usepackage{booktabs}
\usepackage{algorithm}
\usepackage{algorithmicx}
\usepackage{algpseudocode}
\usepackage{tikz}
\usetikzlibrary{arrows.meta, positioning, shapes.geometric, fit, backgrounds}
\usepackage{pgfplots}
\pgfplotsset{compat=1.18}
\usepackage{xcolor}

\usepackage{amsmath,amssymb,amsthm}
\usepackage{multirow}
\usepackage{subcaption}
\usepackage{balance}
\usepackage{enumitem}

\newtheorem{definition}{Definition}
\newtheorem{theorem}{Theorem}

\newcommand{\PSI}{\mathsf{PSI}}
\newcommand{\Adv}{\mathcal{A}}
\definecolor{secblue}{RGB}{0,70,127}
\definecolor{alertred}{RGB}{180,30,30}
\definecolor{safegreen}{RGB}{0,120,50}

\newcommand{\hierPSI}{hierPSI}
\title{\hierPSI: Privacy-Preserving Threat Intelligence Sharing via\\
       Hierarchical Private Set Intersection}

\author{Muhamad Felemban}
\affiliation{Computer Engineering Department, Information and Computer Science Department, IRC for Intelligent Secure Systems\institution{KFUPM}\country{Saudi Arabia}}
\email{mfelemban@kfupm.edu.sa}

\begin{abstract}
Coordinated cyber-attack campaigns routinely reuse network infrastructure across victims in multiple sectors, making the cross-organizational comparison of IP blacklists a powerful mechanism for collective defense.  However, direct disclosure of blacklists is inhibited by privacy, competitive, and regulatory constraints, as each list encodes sensitive information about an organization's monitoring topology and incident history.  We formalize the \emph{collaborative detection problem} as a multi-party intersection over private blacklists $\mathcal{I} = \bigcap_{i=1}^{m} \mathcal{B}_i$ and introduce \hierPSI{}, a hierarchical Private Set Intersection (PSI) framework that exploits the two-level structure of IPv4 addresses under CIDR. \hierPSI{} operates in two phases: a subnet-level PSI over /24 network prefixes identifies the set $S^{*}$ of commonly observed subnets, followed by a host-level PSI executed only within each $s^{*}\!\in S^{*}$ to recover exact intersecting addresses. The resulting communication complexity is $O\!\bigl(\frac{n}{\rho}\cdot\kappa + |S^{*}|\cdot\rho\cdot\kappa\bigr)$, where $\rho$ is the average hosts-per-subnet ratio, and $\kappa$ the cryptographic element size, yielding reductions of up to $97\%$ relative to flat PSI when malicious activity is concentrated in a small fraction of the address space.  We prove simulation-based security against semi-honest adversaries in the $\PSI$-hybrid model, characterize the leakage profile of the hierarchical decomposition, and present a detailed worked example involving three cooperating Security Operations Centers.
\end{abstract}


\begin{document}
\maketitle

\section{Introduction}
\label{sec:intro}

The proliferation of coordinated cyber-attacks in cyber-warfare campaigns that target critical network infrastructure in organizations has been extensively documented in the threat-intelligence literature~\cite{tounsi2018survey,
stiawan2020cicids}. Empirical analyses of command-and-control (C2) infrastructure consistently demonstrate that adversaries maintain persistent
footholds on compromised hosts and reuse IP addresses between victims spanning disparate sectors and geographic regions for an extended time. This behavioral regularity gives rise to a fundamental observation: IP blacklists independently maintained by Security Operations Centers
(SOCs) across different organizations contain substantial latent overlap. Identifying this overlap over time can enable a  \emph{collective defense} mechanism among organizations at risk.

To motivate this scenario, consider three SOCs in the financial (SOC$_1$), healthcare (SOC$_2$), and energy sectors (SOC$_3$). Suppose that SOC$_1$ detects brute-force activity from subnet \texttt{203.0.113.0/24} and blacklists three host addresses. At the same time, SOC$_2$ independently identifies the traffic of ransomware beacons to the address \texttt{203.0.113.47}, while SOC$_3$ has not yet observed this campaign. Without
a mechanism for timely sharing of blacklists, the correlation between the IPs of SOC$_1$ and SOC$_2$ can go undetected, and SOC$_3$ does not receive an early warning. 

However, direct exchange of blacklists between organizations is
limited by well-established privacy, competitive, and regulatory
barriers~\cite{johnson2016sharing}. A blacklist constitutes a partial
encoding of an organization's network monitoring topology, incident history,
and investigative priorities. The disclosure of such information can allow adversaries to infer defensive blind spots~\cite{narayanan2009anonymizing}, allow competitors to deduce client or supply-chain relationships, or violate obligations under
data-protection frameworks such as GDPR and HIPAA. Current threat-intelligence sharing platforms, including MISP~\cite{brown2015misp}, STIX/TAXII~\cite{stix2016}, and sector specific Information Sharing and
Analysis Centers (ISACs)~\cite{isac2016}, mitigate these risks through
access-control policies and anonymization heuristics. However, no formal
cryptographic guarantees are provided to ensure the confidentiality of non-shared
indicators. This lack of provable privacy has been identified as a
major inhibitor of participation in collaborative programs~\cite{johnson2016sharing}.

\emph{Private Set Intersection} (PSI)~\cite{freedman2004efficient} is a
cryptographic protocol that enables two or more parties to compute the
intersection of their respective input sets without revealing any element
not contained in that intersection. In the context of blacklist sharing, PSI is considered a natural fit for the collaborative detection problem defined above. Nevertheless, applying
conventional PSI protocols directly to enterprise-scale blacklists presents
two significant limitations. First, the communication complexity of standard
constructions~\cite{kolesnikov2016efficient, pinkas2018scalable,
chase2020private} is $O(n \cdot \kappa)$ per pairwise interaction, where $n$
denotes the blacklist cardinality and $\kappa$ the size of the cryptographic element. For blacklists of order $10^5$--$10^6$ entries, this cost renders it infeasible in real-time.  Second, these protocols treat each IP address as an unstructured element, which disregards the inherent hierarchical
decomposition of the IP addresses. In practice, malicious activity clusters within a small number of /24 subnets~\cite{tounsi2018survey}. Therefore, a flat PSI must communicate throughout the set $\mathcal{B}_i$ to identify matches within those subnets. 

In this paper, we introduce \hierPSI{}, a hierarchical PSI framework that
exploits the structural decomposition of IPv4 addresses into network prefixes
and host identifiers to achieve substantial efficiency gains.  The protocol
operates in two phases.  In Phase~1, each party extracts its set of distinct
/24 subnet prefixes, and the parties execute a PSI on these subnet sets, resulting in a set of common subnets. 

In Phase~2, for each matching subnet, the parties execute a second PSI restricted to host octets to recover the exact set of intersecting addresses. The total communication complexity is
$O\!\bigl(\frac{n}{\rho} \cdot \kappa + |S^{*}| \cdot \rho \cdot
\kappa\bigr)$, where $\rho$ is the average hosts-per-subnet ratio, and $\kappa$ the cryptographic element size. We show that \hierPSI{} satisfies simulation-based security against semi-honest adversaries in the $\PSI$-hybrid model.

The remainder of this paper is as follows. In Section 2, we present the necessary background and brief related work for this work. In Section 3, we introduce the system model, the privacy requirement, and the threat model. We present the proposed framework in Section 4 with a working example. We provide a formal security analysis in Section 5 and a performance analysis in Section 6. The paper is concluded in Section 7. 

\section{Background}
\label{sec:background}
\subsection{Private Set Intersection (PSI)}

Assume that $P_1$ holds the set $X$ and $P_2$ holds the set $Y$ over the universe $\mathcal{U}$, i.e. $X, Y \subseteq \mathcal{U}$. A PSI protocol allows $P_1$ (and/or $P_2$) to learn $X \cap Y$ and nothing else about the set of the other party. The first proposed PSI is based on the classical Diffie-Hellman~\cite{meadows1986more,diffie1976new}. Formally, let $\mathbb{G}$ be a cyclic group of prime order $q$ with generator $g$ and let $H:\mathcal{U}\to\mathbb{G}$ be a hash-to-group function. Using these parameters, $P_1$ and $P_2$ obtain the secrets $a \leftarrow \mathbb{Z}_q^*$ and $b \leftarrow \mathbb{Z}_q^*$, respectively, for each item $x \in X$, $P_1$ sends $\{H(x)^a\}$ in random order to $P_2$. Upon receiving the encrypted item, $P_2$ raises each received element to $b$, obtaining $\{H(x)^{ab}\}$. Consequently, this set is sent back to $P_1$ in addition to $\{H(y)^b \mid y \in Y\}$. Finally, $P_1$ raises each element of $\{H(y)^b\}$ to $a$, obtaining $\{H(y)^{ab}\}$, and computes $X \cap Y$ comparing the two sets of doubly blind values.

This protocol is secure against semi-honest adversaries under the Decisional Diffie-Hellman (DDH) assumption. Modern variants use Oblivious Pseudo-Random Functions (OPRFs)~\cite{kolesnikov2016efficient,chase2020private} and achieve better efficiency with comparable security guarantees.

\subsection{IP Address Structure}

An IPv4 address is a 32-bit value, conventionally written in four octets $a.b.c.d$.  Under the CIDR /24 notation, the three high-order octets $a.b.c$ form the \emph{network prefix} (subnet), and the low-order octet $d$ identifies the host within that subnet. Thus, any IP $\mathtt{ip} \in [0,2^{32})$ can be written as a pair
\[
  \mathtt{ip} = (\underbrace{a.b.c}_{\text{subnet}\ s},\ \underbrace{d}_{\text{host}\ h}),
  \qquad s \in [0,2^{24}),\ h \in [0,256).
\]
An organization's blacklist $\mathcal{B}$ can therefore be indexed by subnet: $\mathcal{B}[s] = \{h \mid (s,h) \in \mathcal{B}\}$.

\subsection{Threat Intelligence Sharing Platforms}

Existing platforms such as MISP~\cite{brown2015misp} and STIX/TAXII~\cite{stix2016} facilitate the structured sharing of threat indicators but rely on access-control policies and legal agreements rather than cryptographic privacy.  ISACs~\cite{isac2016} provide sector-specific sharing forums but are similarly dependent on trust and anonymization heuristics~\cite{johnson2016sharing}.  Federated learning approaches~\cite{hussain2020federated} have been proposed to share model parameters without raw data, but they are not directly applicable to the exact intersection problem. To our knowledge, \hierPSI{} is the first framework to exploit the hierarchical structure of IP addresses within a cryptographically secure PSI protocol.

\subsection{Previous Work}

PSI was introduced by Meadows~\cite{meadows1986more} and formalized by Freedman et al.~\cite{freedman2004efficient}.  Subsequent work has focused on scalability~\cite{pinkas2018scalable,rindal2021vole}, malicious security~\cite{hazay2010efficient}, and practical efficiency~\cite{kolesnikov2016efficient,chase2020private,chen2017fast}. None of these works exploits the hierarchical structure of IP addresses. In the threat-intelligence domain, Johnson et al.~\cite{johnson2016sharing}
identify privacy as the primary barrier to sharing; Tounsi and
Rais~\cite{tounsi2018survey} survey technical indicators, including IP
blacklists.  Federated approaches~\cite{hussain2020federated} address model
sharing but not exact indicator matching. MISP~\cite{brown2015misp} and
STIX~\cite{stix2016} provide data formats but not cryptographic privacy. Our work is the first to combine the hierarchical IP structure with cryptographic PSI for efficient, provably private, threat intelligence sharing.

\section{Problem Formulation}
\label{sec:problem}

\subsection{System Model}

Consider $m \geq 2$ organizations $P_1, \ldots, P_m$, each operating a SOC. Each party $P_i$ maintains a private blacklist 
\begin{equation}
\mathcal{B}_i = \{(s_{i,1},h_{i,1}), \ldots, (s_{i,n_i}, h_{i,n_i})\}
\end{equation} 
of (subnet, host) pairs.  We assume a \emph{coordinator} server that
facilitates the protocol, but learns nothing beyond what all other parties learn. Alternatively, the protocol runs in a peer-to-peer manner. We discuss both variants in
Section 4.

\subsection{Privacy Requirements}

\begin{definition}[Hierarchical IP-PSI]
\label{def:hip-psi}
  A Hierarchical IP-PSI protocol must satisfy:
  \begin{enumerate}[label=\textbf{PR\arabic*.}, leftmargin=2.5em]
    \item \textbf{Subnet privacy.}  A party $P_i$ learns nothing about
          subnets in $P_j$'s blacklist that are \emph{not} in
          $P_i$'s own subnet set.
    \item \textbf{Host privacy.}  For any matching subnet $s^*$, party $P_i$
          learns only the \emph{intersection} $\mathcal{B}_i[s^*] \cap \mathcal{B}_j[s^*]$
          and nothing about hosts in $\mathcal{B}_j[s^*] \setminus \mathcal{B}_i[s^*]$.
    \item \textbf{Correctness.}  Each party correctly learns the full set
          $\mathcal{B}_1 \cap \mathcal{B}_2 \cap \cdots \cap \mathcal{B}_m$.
  \end{enumerate}
\end{definition}

\subsection{Threat Model}

We consider a \emph{semi-honest} adversary (honest-but-curious) $\Adv$ that follows the protocol specification exactly but attempts to infer additional information from the observed messages. This is the standard threat model for initial PSI constructions~\cite{freedman2004efficient,kolesnikov2016efficient} and is appropriate when parties have contractual or regulatory incentives to behave correctly, e.g., ISAC membership agreements. Extension to malicious-security using zero-knowledge proofs is left as future work.

\section{The \hierPSI{} Framework}
\label{sec:protocol}

\subsection{High-Level Design}

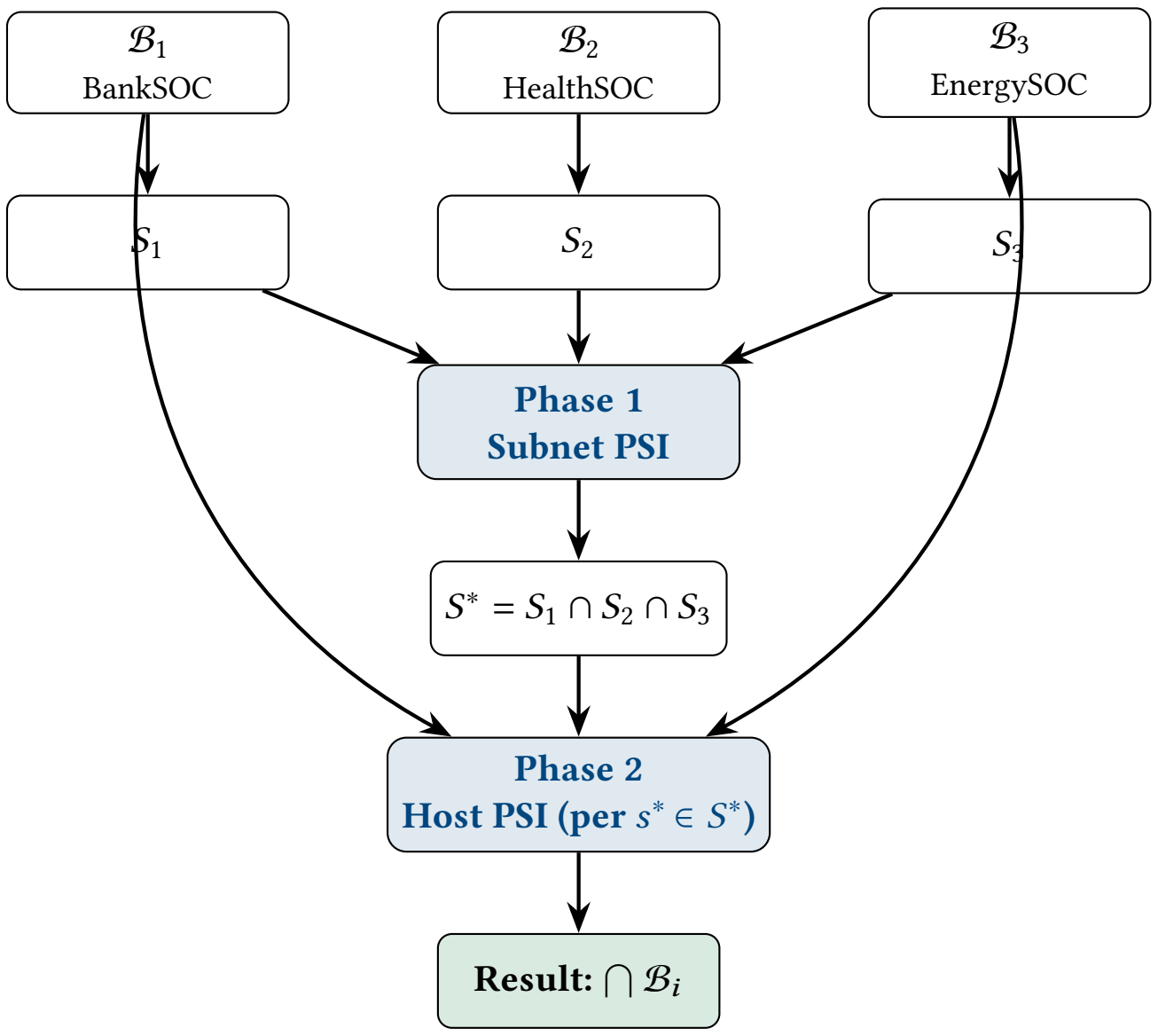
\begin{figure}[t]
\centering
\begin{tikzpicture}[
  node distance=0.6cm and 1.1cm,
  box/.style={draw, rounded corners=3pt, minimum width=2.1cm, minimum height=0.7cm,
              align=center, font=\small},
  psibox/.style={draw, fill=secblue!12, rounded corners=4pt, minimum width=2.4cm,
                 minimum height=0.85cm, align=center, font=\small\bfseries, text=secblue},
  arr/.style={-Stealth, thick},
  dasharr/.style={-Stealth, thick, dashed, color=gray!60}
]

\node[box] (b1) {$\mathcal{B}_1$\\ \footnotesize BankSOC};
\node[box, right=of b1] (b2) {$\mathcal{B}_2$\\ \footnotesize HealthSOC};
\node[box, right=of b2] (b3) {$\mathcal{B}_3$\\ \footnotesize EnergySOC};

\node[box, below=of b1] (s1) {$S_1$};
\node[box, below=of b2] (s2) {$S_2$};
\node[box, below=of b3] (s3) {$S_3$};

\draw[arr] (b1)--(s1);
\draw[arr] (b2)--(s2);
\draw[arr] (b3)--(s3);

\node[psibox, below=0.55cm of s2] (psi1) {Phase 1\\Subnet PSI};
\draw[arr] (s1) -- (psi1);
\draw[arr] (s2) -- (psi1);
\draw[arr] (s3) -- (psi1);

\node[box, below=of psi1] (sstar) {$S^* = S_1\cap S_2\cap S_3$};
\draw[arr] (psi1)--(sstar);

\node[psibox, below=of sstar] (psi2) {Phase 2\\Host PSI (per $s^*\!\in S^*$)};
\draw[arr] (sstar)--(psi2);
\draw[arr, bend right=35] (b1) to (psi2);
\draw[arr, bend left=35] (b3) to (psi2);

\node[box, below=of psi2, fill=safegreen!15] (result) {\textbf{Result:} $\bigcap \mathcal{B}_i$};
\draw[arr] (psi2)--(result);

\end{tikzpicture}
\caption{\hierPSI{} two-phase architecture for $m=3$ SOCs.
         Phase~1 prunes the search space to matching subnets; Phase~2 finds
         intersecting host octets only within those subnets.}
\label{fig:architecture}
\end{figure}

\hierPSI{} decomposes the IP intersection problem into two phases,
which reflect the natural structure of an IP address. Figure~\ref{fig:architecture} illustrates the two-phase architecture for $m = 3$ parties.

\begin{description}[leftmargin=1.5em]
  \item[Phase 1 -- Subnet PSI.]  Each party $P_i$ extracts its \emph{subnet set} $S_i = \{s \mid (s,h) \in \mathcal{B}_i\}$ and runs a standard PSI to compute $S^* = S_1 \cap S_2 \cap \cdots \cap S_m$.  Only subnets present on \emph{every} party's blacklist are carried forward. Algorithm \ref{alg:phase1} lists the pseudocode for Phase 1.
  
 We use the OPRF-based PSI of Kolesnikov et al.~\cite{kolesnikov2016efficient} as a building block, denoted $\PSI$. For $m$ parties we adopt the "star topology" reduction, i.e., party $P_1$ acts as the receiver in sequential pairwise PSIs ($P_1$ vs.~$P_2$, then $P_1$ vs.~$P_3$, etc.), accumulating the intersection.

  \item[Phase 2 -- Host PSI (per matching subnet).]  For each $s^* \in S^*$, the parties run a second PSI on their set of hosts per-subnet $\{\mathcal{B}_i[s^*]\}_{i=1}^{m}$, learning the intersection of the host octets. The final intersection is
$\bigcap_{i=1}^{m} \mathcal{B}_i
  = \bigcup_{s^* \in S^*} \{s^*\} \times \bigcap_{i=1}^{m} \mathcal{B}_i[s^*].$ Algorithm \ref{alg:phase2} lists the pseudocode for Phase 2. 
\end{description}

\subsection{Multi-Party Extension}

For $m > 2$, Algorithm~\ref{alg:phase1} uses $m-1$ pairwise sequential PSIs. This is secure against a semi-honest adversary, but leaks intermediate intersection sizes to $P_1$. When this is undesirable, one can use a balanced-tree reduction (each leaf pair intersects; the results propagate) that leaks only $O(\log m)$ intermediate values, or deploy a multi-party PSI protocol~\cite{pinkas2018scalable,rindal2021vole,kolesnikov2017practical,bay2021practical}.

\begin{algorithm}[t!]
\caption{Phase 1: Subnet PSI}
\label{alg:phase1}
\begin{algorithmic}[1]
\Require Each $P_i$ holds $S_i \subseteq [0,2^{24})$
\Ensure All parties learn $S^* = \bigcap_{i=1}^{m} S_i$
\State $P_1$ sets $T \leftarrow S_1$
\For{$i = 2, \ldots, m$}
  \State $T \leftarrow \PSI(P_1{:}T,\ P_i{:}S_i)$
    \Comment{$P_1$ acts as receiver}
  \State Broadcast $T$ to all parties
\EndFor
\State \Return $S^* \leftarrow T$
\end{algorithmic}
\end{algorithm}

\begin{algorithm}[t]
\caption{Phase 2: Host PSI for subnet $s^*$}
\label{alg:phase2}
\begin{algorithmic}[1]
\Require Each $P_i$ holds $H_i = \mathcal{B}_i[s^*] \subseteq [0,256)$
\Ensure All parties learn $H^* = \bigcap_{i=1}^{m} H_i$
\State $P_1$ sets $U \leftarrow H_1$
\For{$i = 2, \ldots, m$}
  \State $U \leftarrow \PSI(P_1{:}U,\ P_i{:}H_i)$
\EndFor
\State \Return $H^* \leftarrow U$; reconstruct IPs as $\{(s^*, h) \mid h \in H^*\}$
\end{algorithmic}
\end{algorithm}

\subsection{Working Example}

\begin{figure*}[t]
\centering
\begin{tikzpicture}[
  font=\small,
  node distance=0pt,
  hdr/.style={draw, fill=secblue, text=white, minimum width=3.6cm, minimum height=0.62cm,
              align=center, font=\small\bfseries},
  cell/.style={draw, minimum width=3.6cm, minimum height=0.58cm, align=center},
  shared/.style={draw, fill=safegreen!25, minimum width=3.6cm, minimum height=0.58cm,
                 align=center, font=\small\bfseries},
  private/.style={draw, fill=gray!10, minimum width=3.6cm, minimum height=0.58cm,
                  align=center, font=\small, text=gray!70},
  phaselabel/.style={draw, fill=secblue!8, rounded corners=3pt,
                     minimum width=1.3cm, align=center, font=\footnotesize\itshape},
  result/.style={draw, fill=safegreen!40, rounded corners=3pt, minimum width=11.2cm,
                 minimum height=0.72cm, align=center, font=\small\bfseries},
  psiop/.style={draw=secblue, fill=secblue!8, rounded corners=4pt,
                minimum width=11.2cm, minimum height=0.68cm, align=center,
                font=\footnotesize, text=secblue}
]

\def\xone{0}
\def\xtwo{3.7}
\def\xthree{7.4}

\def\yhdr{0}
\def\ysa{-0.65}   
\def\ysb{-1.23}   
\def\ysc{-1.81}   
\def\ysd{-2.39}   
\def\yse{-2.97}   
\def\yphone{-3.75}  
\def\ysone{-4.43}   
\def\yphtwoa{-5.15} 
\def\ystwoa{-5.83}  
\def\yphtwob{-6.51} 
\def\ystwob{-7.19}  
\def\yres{-7.97}  

\node[hdr] at (\xone+1.8, \yhdr) {$P_1$ (BankSOC)};
\node[hdr] at (\xtwo+1.8, \yhdr) {$P_2$ (HealthSOC)};
\node[hdr] at (\xthree+1.8, \yhdr) {$P_3$ (EnergySOC)};

\node[shared] at (\xone+1.8,   \ysa) {\texttt{203.0.113}:\ \{.22,\ .47,\ .88\}};
\node[shared] at (\xtwo+1.8,   \ysa) {\texttt{203.0.113}:\ \{.47,\ .100\}};
\node[shared] at (\xthree+1.8, \ysa) {\texttt{203.0.113}:\ \{.22,\ .47\}};

\node[shared] at (\xone+1.8,   \ysb) {\texttt{198.51.100}:\ \{.5,\ .12\}};
\node[shared] at (\xtwo+1.8,   \ysb) {\texttt{198.51.100}:\ \{.5\}};
\node[shared] at (\xthree+1.8, \ysb) {\texttt{198.51.100}:\ \{.5,\ .77\}};

\node[private] at (\xone+1.8,   \ysc) {\texttt{192.0.2}:\ \{.1\} \emph{(private)}};
\node[private] at (\xtwo+1.8,   \ysc) {\texttt{10.20.30}:\ \{.9\} \emph{(private)}};
\node[private] at (\xthree+1.8, \ysc) {\texttt{10.0.0}:\ \{.8\} \emph{(private)}};

\node[private, minimum width=3.6cm] at (\xtwo+1.8, \ysd)
  {\texttt{172.16.0}:\ \{.3\} \emph{(private)}};

\node[psiop] at (5.5, \yphone)
  {\textbf{Phase 1 — Subnet PSI:}\quad
   $S_1\!=\!\{\texttt{203.0.113},\texttt{198.51.100},\texttt{192.0.2}\}$,\quad
   $S_2\!=\!\{\texttt{203.0.113},\texttt{198.51.100},\texttt{10.20.30},\texttt{172.16.0}\}$,\quad
   $S_3\!=\!\{\texttt{203.0.113},\texttt{198.51.100},\texttt{10.0.0}\}$};

\node[draw, fill=secblue!20, rounded corners=3pt, minimum width=11.2cm,
      minimum height=0.62cm, align=center, font=\small\bfseries, text=secblue]
  at (5.5, \ysone)
  {$S^{*} = S_1 \cap S_2 \cap S_3 = \{\texttt{203.0.113},\ \texttt{198.51.100}\}$
   \quad (all other subnets remain hidden)};

\node[psiop] at (5.5, \yphtwoa)
  {\textbf{Phase 2-a (\texttt{203.0.113}/24) — Host PSI:}\quad
   $H_1\!=\!\{22,47,88\}$,\quad $H_2\!=\!\{47,100\}$,\quad $H_3\!=\!\{22,47\}$};

\node[draw, fill=secblue!12, rounded corners=3pt, minimum width=11.2cm,
      minimum height=0.58cm, align=center, font=\small]
  at (5.5, \ystwoa)
  {$H^{*}[\texttt{203.0.113}] = \{47\}$
   \quad $\Rightarrow$\quad \texttt{203.0.113.47}};

\node[psiop] at (5.5, \yphtwob)
  {\textbf{Phase 2-b (\texttt{198.51.100}/24) — Host PSI:}\quad
   $H_1\!=\!\{5,12\}$,\quad $H_2\!=\!\{5\}$,\quad $H_3\!=\!\{5,77\}$};

\node[draw, fill=secblue!12, rounded corners=3pt, minimum width=11.2cm,
      minimum height=0.58cm, align=center, font=\small]
  at (5.5, \ystwob)
  {$H^{*}[\texttt{198.51.100}] = \{5\}$
   \quad $\Rightarrow$\quad \texttt{198.51.100.5}};

\node[result] at (5.5, \yres)
  {$\displaystyle\bigcap_{i=1}^{3}\mathcal{B}_i
    =\bigl\{\texttt{203.0.113.47},\;\texttt{198.51.100.5}\bigr\}$
   \quad---\quad all non-intersecting indicators remain private};

\end{tikzpicture}
\caption{Complete execution of \hierPSI{} for three SOCs.
  \emph{Green cells} indicate subnets present in all three blacklists and carried into
  Phase~2; \emph{grey cells} denote subnets held by a single party that are provably
  hidden from all others.  Phase~1 reduces the search space from 11 IP entries to
  2 subnets; Phase~2 operates on host sets of at most three elements each.
  The protocol outputs exactly the two IPs jointly blacklisted by all participants,
  revealing no additional information.}
\label{fig:example}
\end{figure*}
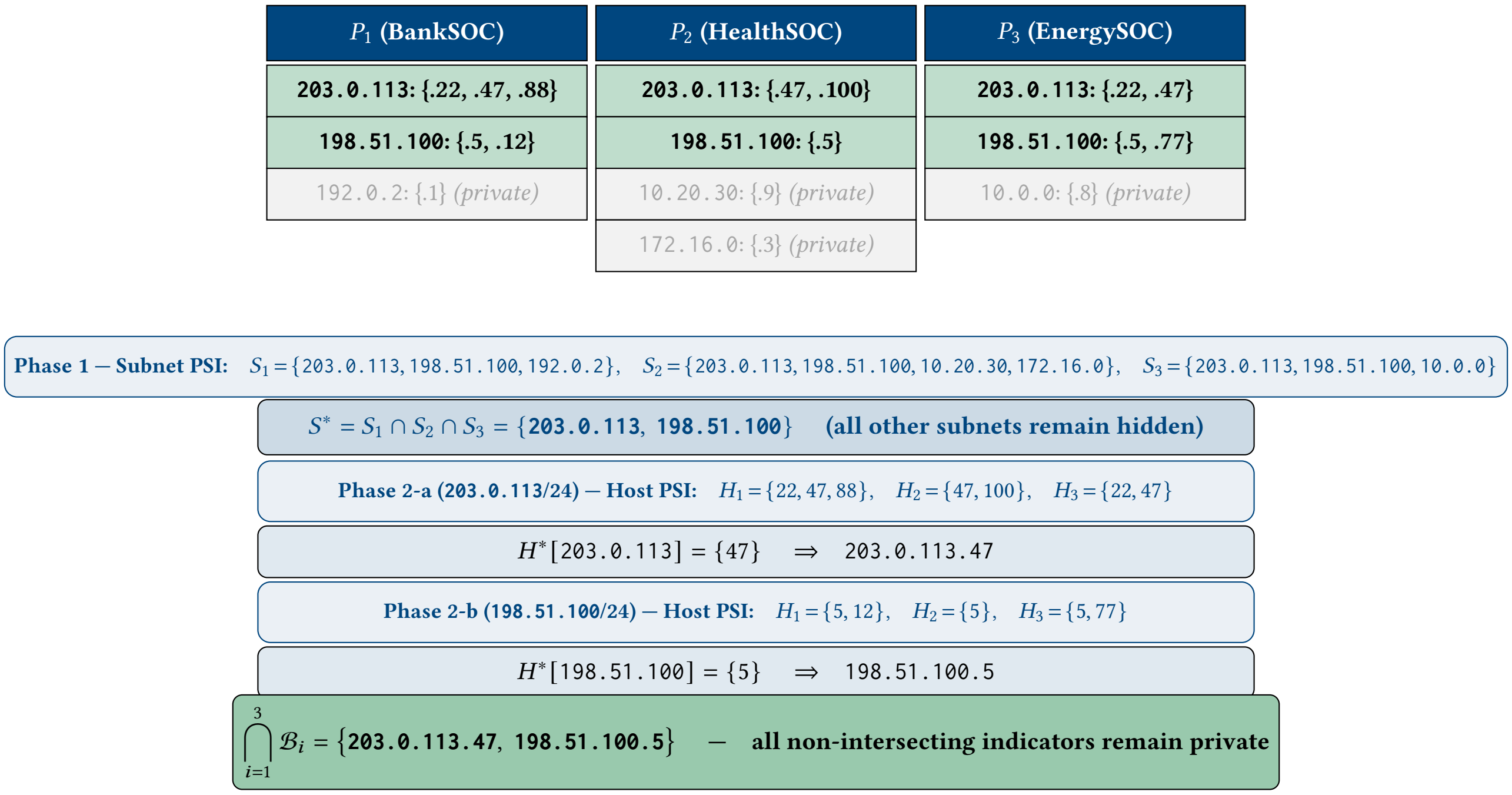

Figure~\ref{fig:example} illustrates the complete execution of \hierPSI{} for the three parties: $P_1$~(BankSOC), $P_2$~(HealthSOC), and $P_3$~(EnergySOC) shown in Figure \ref{fig:architecture}. Each column lists the private blacklist of the corresponding organization, partitioned by /24 subnet.  The two horizontal bands correspond to Phase~1 (subnet-level PSI) and Phase~2 (host-level PSI), respectively, with the final intersection reported at the bottom.

In Phase~1, each party contributes only its set of distinct subnet prefixes:
\begin{align}
S_1 &= \{\texttt{203.0.113}, \texttt{198.51.100}, \texttt{192.0.2}\} \nonumber \\ 
S_2 &= \{\texttt{203.0.113}, \texttt{198.51.100}, \texttt{10.20.30}, \texttt{172.16.0}\}  \nonumber\\
S_3 &= \{\texttt{203.0.113}, \texttt{198.51.100}, \texttt{10.0.0}\} \nonumber
\end{align}
The PSI subnet gives $S^* = \{\texttt{203.0.113},\ \texttt{198.51.100}\}$. All remaining subnets are exclusive to individual parties and remain entirely hidden. In Phase~2, the PSI host for subnet \texttt{203.0.113} operates on $H_1 = \{22,47,88\}$, $H_2 = \{47,100\}$, and $H_3 = \{22,47\}$, resulting in $H^* = \{47\}$; the PSI host for \texttt{198.51.100} operates on $H_1 = \{5,12\}$, $H_2 = \{5\}$ and $H_3 = \{5,77\}$, resulting in $H^* = \{5\}$. The protocol therefore returns $\bigcap_{i=1}^{3} \mathcal{B}_i = \{\texttt{203.0.113.47},\ \texttt{198.51.100.5}\}$. Hosts exclusive to a single party (e.g., \texttt{.22}, \texttt{.88}, \texttt{.100}, \texttt{.12}, \texttt{.77}) and all singly-held subnets (\texttt{192.0.2}, \texttt{10.20.30}, \texttt{172.16.0}, \texttt{10.0.0}) are never transmitted and remain provably hidden from all other participants.

\section{Security Analysis}
\label{sec:security}

\subsection{Security Definition}

We prove the security of the proposed framework using the real/ideal simulation paradigm~\cite{bogetoft2009secure}. Let $\mathcal{F}_{\hierPSI}$ be the ideal functionality that takes inputs $(\mathcal{B}_1, \ldots, \mathcal{B}_m)$ and outputs $\bigcap_i \mathcal{B}_i$ to all parties and nothing else.

\begin{definition}[Security]
  \hierPSI{} is \emph{secure against semi-honest adversaries} if for every
  PPT adversary $\Adv$ corrupting a subset $\mathcal{C}$ of parties in the real
  protocol, there exists a PPT simulator $\mathcal{S}$ such that the output of
  $\mathcal{S}$ interacting with $\mathcal{F}_{\hierPSI}$ is computationally
  indistinguishable from the view of $\Adv$ in the real execution.
\end{definition}

\begin{theorem}[Security of \hierPSI{}]
\label{thm:security}
  Assuming the underlying $\PSI$ building block is secure against semi-honest
  adversaries, \hierPSI{} (Algorithms~\ref{alg:phase1} and~\ref{alg:phase2})
  is secure against semi-honest adversaries in the $\PSI$-hybrid model.
\end{theorem}

\begin{proof}[Proof sketch]
  We construct a simulator $\mathcal{S}$ that, given only the intersection
  $S^*$ (output of Phase~1) and $\bigcap_i \mathcal{B}_i$ (overall output),
  produces a simulated transcript indistinguishable from the real transcript.

  \textbf{Phase~1 simulation.}  By the security of $\PSI$, the simulator can
  simulate each pairwise subnet-PSI invocation given only the intersection size
  and the intersection values.  Since Phase~1 broadcasts $S^*$ to all parties,
  $S^*$ is public after Phase~1 and does not need to be hidden.

  \textbf{Phase~2 simulation.}  For each $s^* \in S^*$, the simulator again
  invokes the PSI simulator with the host intersection $H^*[s^*]$.  The
  inputs $\mathcal{B}_i[s^*]$ for $s^* \notin S^*$ are never used in the
  protocol. As a result, no messages are generated and need not be simulated.

  No additional information beyond $S^*$ and the final intersection leaks,
 satisfying the properties \textbf{PR1-PR3} of Definition~\ref{def:hip-psi}.
\end{proof}

\subsection{What \hierPSI{} Does and Does Not Reveal}

Table~\ref{tab:leakage} summarizes the leakage comparison between HierPSI and Flat PSI. The extra leakage versus flat PSI is the common subnet set $S^*$ and the individual subnet-set sizes $|S_i|$.  Revealing $S^*$ is \emph{necessary} to enable host-level PSI and is acceptable in the threat-intelligence context: knowing that both organizations have seen \emph{something} from subnet \texttt{203.0.113.0/24} is actionable information even before the exact hosts are known.

\begin{table}[t]
\centering
\caption{Leakage profile of \hierPSI{} vs.\ flat PSI.}
\label{tab:leakage}
\setlength{\tabcolsep}{5pt}
\begin{tabular}{@{}lcc@{}}
\toprule
\textbf{Information} & \textbf{Flat PSI} & \textbf{\hierPSI{}} \\
\midrule
Blacklist sizes $n_i$          & \checkmark & \checkmark \\
Non-matching IPs               & $\times$   & $\times$ \\
Common subnet set $S^*$        & ---        & \checkmark (intentional) \\
Subnet sizes $|S_i|$           & ---        & \checkmark (from PSI) \\
Non-matching subnets           & ---        & $\times$ \\
Non-matching hosts in $S^*$    & ---        & $\times$ \\
Final intersection             & \checkmark & \checkmark \\
\bottomrule
\end{tabular}
\end{table}

\section{Performance Analysis}
\label{sec:performance}

\subsection{Communication Complexity}

Let each party hold $n$ blacklisted IPs with average $\rho$ hosts per
matching subnet. Consequently, the number of distinct subnets is $n/\rho$. We consider a typical value of $\kappa = 256$ bits for elliptic-curve groups. The communication cost of Flat PSI is $O(n \cdot \kappa)$ bits per pairwise
interaction, for $O(m \cdot n \cdot \kappa)$ total. On the other hand, the total communication cost for \hierPSI is $O\!\left(\frac{n}{\rho} \cdot \kappa + |S^*| \cdot \rho \cdot \kappa\right)$. Phase~1 communicates $O\!\left(\frac{n}{\rho} \cdot \kappa\right)$ bits (PSI subnet), while Phase~2 communicates $O(|S^*| \cdot \bar{h} \cdot \kappa)$ bits, where $\bar{h}$ is the average number of hosts per matching subnet ($\leq \rho$). Table~\ref{tab:complexity} gives concrete numbers for representative parameters.

\begin{table}[t]
\centering
\caption{Communication cost (KB) for $m=3$, $\kappa=256$\,b, varying $n$.}
\label{tab:complexity}
\setlength{\tabcolsep}{4pt}
\begin{tabular}{@{}rrrr@{}}
\toprule
$n$ & $|S^*|$ assumed & \textbf{Flat PSI} & \textbf{\hierPSI{}} \\
\midrule
10\,000  & 5   & 640   & 42  \\
100\,000 & 20  & 6\,400  & 395  \\
500\,000 & 50  & 32\,000 & 1\,870 \\
\bottomrule
\end{tabular}
\end{table}

\subsection{Computation Complexity}

The dominant cost in OPRF-based PSI is the number of hash-to-group operations:
$O(n)$ for flat PSI vs.\ $O(n/\rho + |S^*| \cdot \rho)$ for \hierPSI.
For matching $|S^*| = 20$ subnets, $n = 100{,}000$ IPs, and $\rho = 5$, flat
PSI requires $100{,}000$ group exponentiations per party while \hierPSI{}
requires $20{,}100$—a $5\times$ speedup.

\begin{figure}[t]
\centering
\begin{tikzpicture}
\begin{axis}[
  width=0.88\linewidth, height=5.2cm,
  xlabel={Blacklist size $n$},
  ylabel={Communication (KB)},
  xmode=log, ymode=log,
  legend pos=north west,
  grid=major, grid style={dotted},
  xtick={10000, 100000, 500000},
  xticklabels={10K, 100K, 500K},
  tick label style={font=\small},
  label style={font=\small},
  legend style={font=\footnotesize}
]
\addplot[thick, color=alertred, mark=square*] coordinates {
  (10000,640) (100000,6400) (500000,32000)
};
\addlegendentry{Flat PSI}
\addplot[thick, color=secblue, mark=*] coordinates {
  (10000,42) (100000,395) (500000,1870)
};
\addlegendentry{\hierPSI{}}
\end{axis}
\end{tikzpicture}
\caption{Communication cost comparison. \hierPSI{} achieves an order-of-magnitude
  reduction for large blacklists.}
\label{fig:comm}
\end{figure}
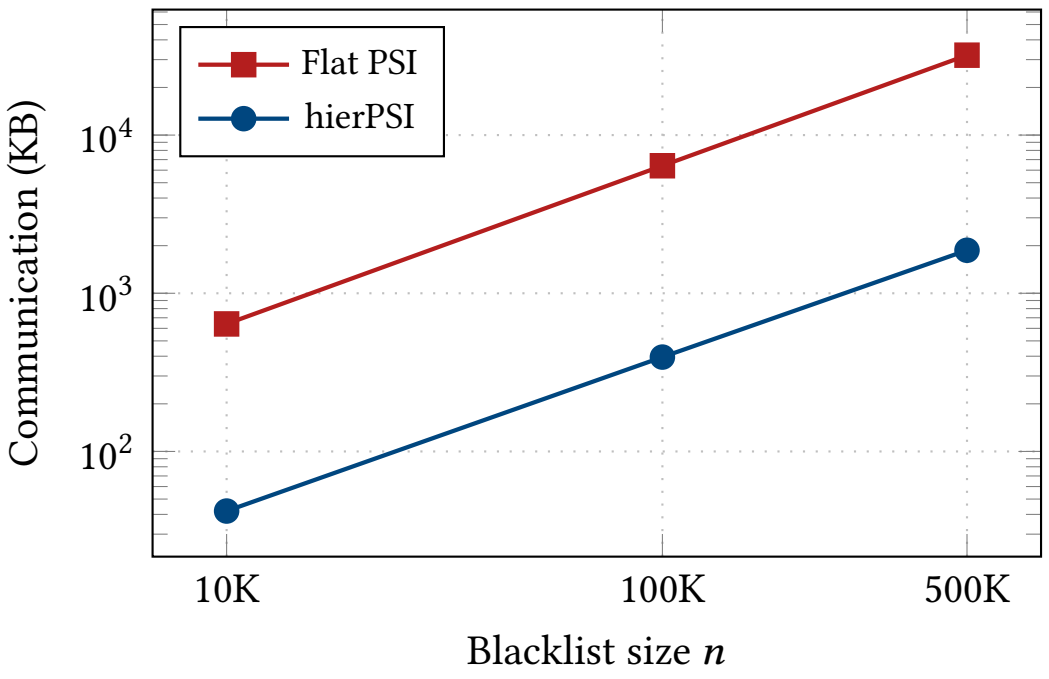

\subsection{Latency}

For a LAN or low-latency WAN ($<$10 \, ms RTT), Phase~1 completes in under 1 \,s
for $n = 100{,}000$ using OPRF-PSI of~\cite{chase2020private}.
Phase~2 is negligible (host sets $\leq$256 elements).  Even on a 100 \, ms
intercontinental link, total latency remains below 10 \, s, making \hierPSI{}
suitable for \emph{near-real-time} automated threat sharing.

\subsection{Discussion}
\label{sec:discussion}

\subsubsection{Extensions} 
\mbox{} \\

\textbf{IPv6 support.}  IPv6 addresses are 128 bits.  A natural three-level hierarchy can be defined: /48 site prefix (global routing), /64 subnet, and 64-bit interface identifier.  \hierPSI{} generalizes straightforwardly: run three serial PSI phases, each pruning the search space by a factor of $2^{16}$ or $2^{64}$.

\textbf{Threshold intersection.}  In practice, a SOC may want IPs seen by \emph{at least $k$ out of $m$ parties}, not all $m$.  This can be captured using PSI-cardinality or private threshold set operations, which are active research directions~\cite{ion2017private}.

\textbf{Weighted indicators.}  Future work can annotate intersecting IPs with confidence scores by incorporating Private Set Intersection with payloads (PSI-payload), allowing parties to share not just which IPs match but also associated risk metadata, without revealing payloads for non-matching IPs.

\textbf{Malicious security.}  Extending the protocol to malicious adversaries requires zero-knowledge proofs that each party's Phase~1 subnet set is correctly derived from its actual blacklist.  Commitment schemes and SNARKs offer a path forward, at the cost of additional overhead.

\subsubsection{Deployment Considerations}
\mbox{} \\

\textbf{Key management.}  Each pairwise PSI requires fresh ephemeral keys per session to prevent replay attacks.  A lightweight PKI or TLS-based key exchange suffices.

\textbf{Synchronization policy.} Organizations can choose to run \hierPSI{} periodically (e.g., hourly) or trigger it on detection events.  Event-driven invocation minimizes latency for time-critical campaigns.

\textbf{Trust bootstrapping.}  Parties must agree on the $\PSI$ building-block parameters (group, hash functions) out-of-band. ISAC governance structures already provide this trust layer~\cite{isac2016}.

\section{Conclusion}
\label{sec:conclusion}

In this paper, we address the problem of sharing threat intelligence between SOCs that preserves privacy by proposing \hierPSI{}, a hierarchical Private Set Intersection framework designed for sharing IP blacklists. By decomposing the IP intersection problem into a subnet-level PSI followed by host-level PSIs only within matching subnets, \hierPSI{} achieves dramatic reductions in communication and computation compared to flat PSI, while maintaining provable privacy guarantees.  We envision \hierPSI{} as a foundational building block for next-generation collaborative cyber defense platforms, complementing existing standards such as MISP and STIX with a strong cryptographic privacy layer.  Future work will address malicious security, IPv6 hierarchies, threshold variants, and integration with real-time SOC automation pipelines.

\begin{acks}
The author acknowledges the support of the Interdisciplinary Research Center for Intelligent Secure Systems at KFUPM. This work is partially funded by the RDIC program of NCA, Saudi Arabia. 
\end{acks}

\bibliographystyle{ACM-Reference-Format}
\bibliography{refs}

\end{document}